\documentclass[12pt,a4paper]{article}
\usepackage{amsmath}
\usepackage{graphicx}%
\usepackage{amsfonts}%
\usepackage{textcomp}
\begin{document}
\title{ Description of $\tau$ decays into three pseudoscalars in the local chiral NJL quark model
}
\author{
Volkov M.K.$^1$ , Pivovarov A.A.$^1$, Nurlan K.$^{1,2}$}
\date{}
\maketitle

\center{\small{
$^1$ Bogoliubov Laboratory of Theoretical Physics, 141980 Dubna, Russia \\
$^2$ The Institute of Nuclear Physics, Almaty, 050032, Kazakhstan
}}

\abstract{In the present review paper, all $\tau$ decays into three pseudoscalars are described quite satisfactorily within the local chiral quark Nambu--Jona-Lasinio model. This model involves only six internal parameters. Decays of the type $\tau \to \pi (\pi, \eta)(\eta, \eta') \nu_\tau$ are not considered here as they were already discussed in a previous review within the nonlocal extended NJL model. The present work serves as a natural continuation of that study.
}

\section{Introduction}
Theoretical study of processes of meson production in $tau$ decays is essential for a deeper understanding of strong interaction effects and the electroweak hadronic current at low energy scales. Such processes are the subject of intensive study at major contemporary collider facilities, including the SLAC National Accelerator Laboratory (BaBar), the Institute of High Energy Physics in Beijing (BES III), the KEK High Energy Accelerator Research Organization (Belle), and the Budker Institute of Nuclear Physics in Novosibirsk (SND, CMD-3), and others. The relevance of this research is underscored by the current experiments conducted by the BES III, Belle II, CMD-3, and SND collaborations as well as by future plans to develop super charm-tau factories.

From a theoretical point of view, the successes of QCD perturbation theory in describing the processes of strong interactions at high energies are well known. The application of perturbation theory at intermediate and low energies of QCD is difficult due to the large value of the coupling constant. The description of strong processes at low energies requires the use of effective phenomenological theories. Various models of these types are developed in the literature. Chiral symmetry of strong interactions is the main approximation for most models. Chiral perturbation theory~\cite{Gasser:1983yg} and its extended versions are widely used for data analysis. The chirally symmetric $\sigma$-model is also used~\cite{Gell-Mann:1960mvl}. Many phenomenological models are based on the use of vector dominance. The dispersion relation method and others were also used.

One of the successful phenomenological models is the NJL chiral quark model. The model is based on a QCD motivated local chiral symmetric four-quark interaction. The model successfully describes the mechanism of spontaneous chiral symmetry breaking. Through the four-quark interaction, light current quarks transform into heavy constituent quarks. It is important to note that the NJL model naturally reproduces vector dominance. Within the framework of the model, it was possible to obtain descriptions of the mass spectrum of mesons, their internal properties, and interactions at low energies with a limited number of internal parameters.

The model parameters are the constituent quark masses, a unified cutoff parameter for quark loops, the 't Hooft constant, and two effective four-quark interaction constants. The parameter values are determined based on the experimentally measured masses of $\pi$, $K$, $\rho$, the mass difference of $\eta$ and $\eta'$ mesons, and from the widths of the weak decay $\pi\to\mu\nu_\mu$ ($F_\pi = 92.4$~MeV) and the strong decay $\rho\to\pi\pi$ ($g_\rho = 6.0$). Using only these six parameters it is possible to obtain a description of the mass spectra, many internal properties and the interaction of scalar, pseudoscalar, vector and axial-vector meson nonets.
The $U(3) \times U(3)$ NJL quark model with the 't Hooft interaction, demonstrates significant advantages over other alternative approaches to the physics of low-energy mesons. Unlike chiral perturbation theory, the NJL model is not limited by the energy $E \sim M_\rho$ and allows the analysis of resonances with masses below 2 GeV, including $\tau$-lepton decays and the description of the first radially excited states of mesons. Compared with quark potential models, it correctly takes into account the chiral symmetry of strong interactions, and also makes it possible to determine both anomalous and non-anomalous decay vertices and widths. 

Various versions of the NJL model were developed by many authors in the works \cite{Nambu:1961tp, Eguchi:1976iz, Kikkawa:1976fe, Volkov:1982zx, Ebert:1982pk, Volkov:1984kq, Volkov:1986zb, Ebert:1985kz, Klimt:1989pm, Klevansky:1992qe, Volkov:1993jw, Hatsuda:1994pi, Ebert:1994mf, Buballa:2003qv, Volkov:2005kw, Volkov:2017arr}. All these works are quite close to each other and differ mainly in the different definitions of internal parameters.
A detailed description of the standard and extended versions of the NJL model we use and its application to the description of strong, weak and electromagnetic interactions of mesons in the ground and first excited states of meson nonets, as well as to the processes of meson production in colliding electron-positron beams and in tau decays is presented in review papers \cite{Volkov:1986zb,Volkov:1993jw,Ebert:1994mf,Volkov:2005kw,Volkov:2017arr}.
In particular, in the work ~\cite{Volkov:2017arr} the decays of a $\tau$ lepton with one meson and two pseudoscalar mesons in the final state as well as the four-particle decay of $\tau \to \pi \pi \eta (\eta') \nu_\tau$ were considered. The present review is a continuation of these studies and is devoted to the description of four-particle tau decays with the production of three pseudoscalar mesons. Calculations were carried out within a simpler local version of the NJL model. The processes $\tau \to \pi \pi \eta (\eta') \nu_\tau$ were not considered, since they were included in the previous review \cite{Volkov:2017arr}. Calculations were carried out taking into account channels with intermediate scalar, pseudoscalar, vector and axial-vector mesons.
The presented material in this review is based on original works published in 2023-2026 \cite{Volkov:2024wsu, K:2023kgj, Volkov:2023pmy, Volkov:2024jnv, Volkov:2023evp}.
A unified description of decays with the production of three mesons in all possible combinations of $\pi$, $K$, $\eta$, and $\eta'$ states is obtained without the use of any additional arbitrary parameters.

This review is organized as follows. The effective Lagrangians that describe the interactions of quarks with $U(3)$ meson nonets of scalar, pseudoscalar, vector, and axial-vector fields are presented in Section 2. The most probable decay, $\tau \to 3\pi \nu_\tau$, accounting for both vector and scalar mesons in the intermediate state is described in Section 3. Section 4 covers $\tau \to K \pi \pi \nu_\tau$ decays with various final-state charge configurations, and numerical estimates for different channels are provided and compared with experimental data. The decays involving a kaon and an $\eta$ meson are described in Section 5. Section 6 examines the decay $\tau \to K K \pi \nu_\tau$, demonstrating that the inclusion of intermediate scalar mesons is essential for this process, much as it is for $\tau \to 3\pi \nu_\tau$. The decay $\tau \to K K K \nu_\tau$ is discussed in Section 7, and it addresses discrepancies in the experimental data and shows that our results are in satisfactory agreement with the averaged experimental value.

\section{Lagrangian for scalar, pseudoscalar, vector, and axial-vector mesons
}
In the review~\cite{Volkov:2017arr}, the simplest $\tau$ lepton decays were considered. In the present work, we continue the investigation of $\tau$ decays. It will be shown that all $\tau$-lepton decays with the production of three pseudoscalar mesons in the final state can also be described within the framework of the NJL model without the introduction of any additional arbitrary parameters.

The quark-meson interaction Lagrangian of the Nambu--Jona-Lasinio model derived in the one-loop quark approximation takes the following form~\cite{Volkov:2005kw}:
\begin{eqnarray}
    \mathcal{L} & = & \bar{q}\left\{\sum_{j=0,\pm}\left[g_\pi\lambda^{\pi^j} \pi^j + g_K\lambda^{K^j} K^j + \frac{1}{2}g_\rho\lambda^{\rho^j} \gamma^\mu \rho_\mu^j + \frac{1}{2}g_{K^*}\lambda^{K^j} \gamma^\mu K^{*j}_\mu + \frac{1}{2}g_{a_1}\lambda^{a_1^j} \gamma^\mu \gamma^5 a_{1\mu}^j \right.\right. \nonumber\\
    && \left.+ \frac{1}{2}g_{K_1}\lambda^{K_1^j} \gamma^\mu \gamma^5 K_{1\mu}^j\right] + g_K\lambda^{\bar{K}^0} \bar{K}^0 + \frac{1}{2}g_{K^*}\lambda^{\bar{K}^0} \gamma^\mu \bar{K}^{*0}_\mu + \frac{1}{2}g_{K_1}\lambda^{\bar{K}_1^0} \gamma^\mu \gamma^5 \bar{K}_{1\mu}^0 \nonumber\\
    && + g_{\eta} \sin{\bar{\theta}}\lambda_u^\eta \gamma^5 \eta + g_{\eta}^s \cos{\bar{\theta}}\lambda_s^\eta \gamma^5 \eta + g_{\eta} \cos{\bar{\theta}}\lambda_u^\eta \gamma^5 \eta' - g_{\eta}^s \sin{\bar{\theta}}\lambda_s^\eta \gamma^5 \eta' \nonumber\\
    && \left. + \frac{1}{2}g_\omega\lambda^{\omega} \gamma^\mu \omega_\mu + \frac{1}{2}g_\phi\lambda^{\phi} \gamma^\mu \phi_\mu + g_{f_0} \cos{\bar{\phi}} \lambda_{f_0} f_0\right\}q,
\end{eqnarray}
where $q$ is a quark triplet with constituent masses $m_d \approx m_u = 270$ MeV and $m_s = 420$ MeV, and the $\eta$ meson mixing angle is $\bar{\theta} = \theta^0 - \theta$, with $\theta^0 = 35.3^\circ$ and $\theta = -19^\circ$. $\lambda$ denotes linear combinations of the Gell-Mann matrices.

The quark-meson interaction constants arise from the renormalization of the Lagrangian in the one-loop quark approximation
\begin{eqnarray}
&g_{\pi} = g_{\eta} = \left(\frac{4}{Z_{\pi}}I_{20}\right)^{-1/2}, \quad
g_{\rho} = g_{\omega} = \left(\frac{2}{3}I_{20}\right)^{-1/2}, \quad
g_{\phi} = \left(\frac{2}{3}I_{02}\right)^{-1/2},& \nonumber\\
&g_K = \left(\frac{4}{Z_{K}}I_{11}\right)^{-1/2}, \quad g_{K^*} = g_{K_1} = \left(\frac{2}{3}I_{11}\right)^{-1/2},& 
\end{eqnarray}
where $Z_\pi$ and $Z_K$ are additional renormalization constants that arise when transitions between axial-vector and pseudoscalar mesons are taken into account
\begin{eqnarray}
    &Z_{\pi} = \left(1 - 6\frac{m_{u}^{2}}{M^{2}_{a_{1}}}\right)^{-1}, \quad Z_{K} = \left(1 - \frac{3}{2}\frac{\left(m_{u} + m_s\right)^{2}}{M^{2}_{K_{1A}}}\right)^{-1},& \nonumber\\
    &M^{2}_{K_{1A}} = \left(\frac{\sin^{2}{\alpha}}{M^{2}_{K_{1}(1270)}} + \frac{\cos^{2}{\alpha}}{M^{2}_{K_{1}(1400)}}\right)^{-1},&
\end{eqnarray}
where $\alpha = 57^\circ$ is the mixing angle for the states $M_{K_{1}(1270)}$ and $M_{K_{1}(1400)}$.

The integrals that appear in quark loops during the renormalization of the Lagrangian take the form
\begin{eqnarray}
\label{integral_1}
	I_{n_{1}n_{2}} =
	-i\frac{N_{c}}{(2\pi)^{4}}\int\frac{\Theta(\Lambda_{4}^{2} + k^2_{\perp})}{(m_{u}^{2} - k^2)^{n_{1}}(m_{s}^{2} - k^2)^{n_{2}}}
	\mathrm{d}^{4}k,
\end{eqnarray}
where $\Lambda_4=1.3$~GeV is the four-dimensional cutoff parameter~\cite{Volkov:1986zb}.

\section{Decay $\tau \to 3\pi \nu_\tau$}
\begin{figure}[h]
    \center{\includegraphics[scale = 0.3]{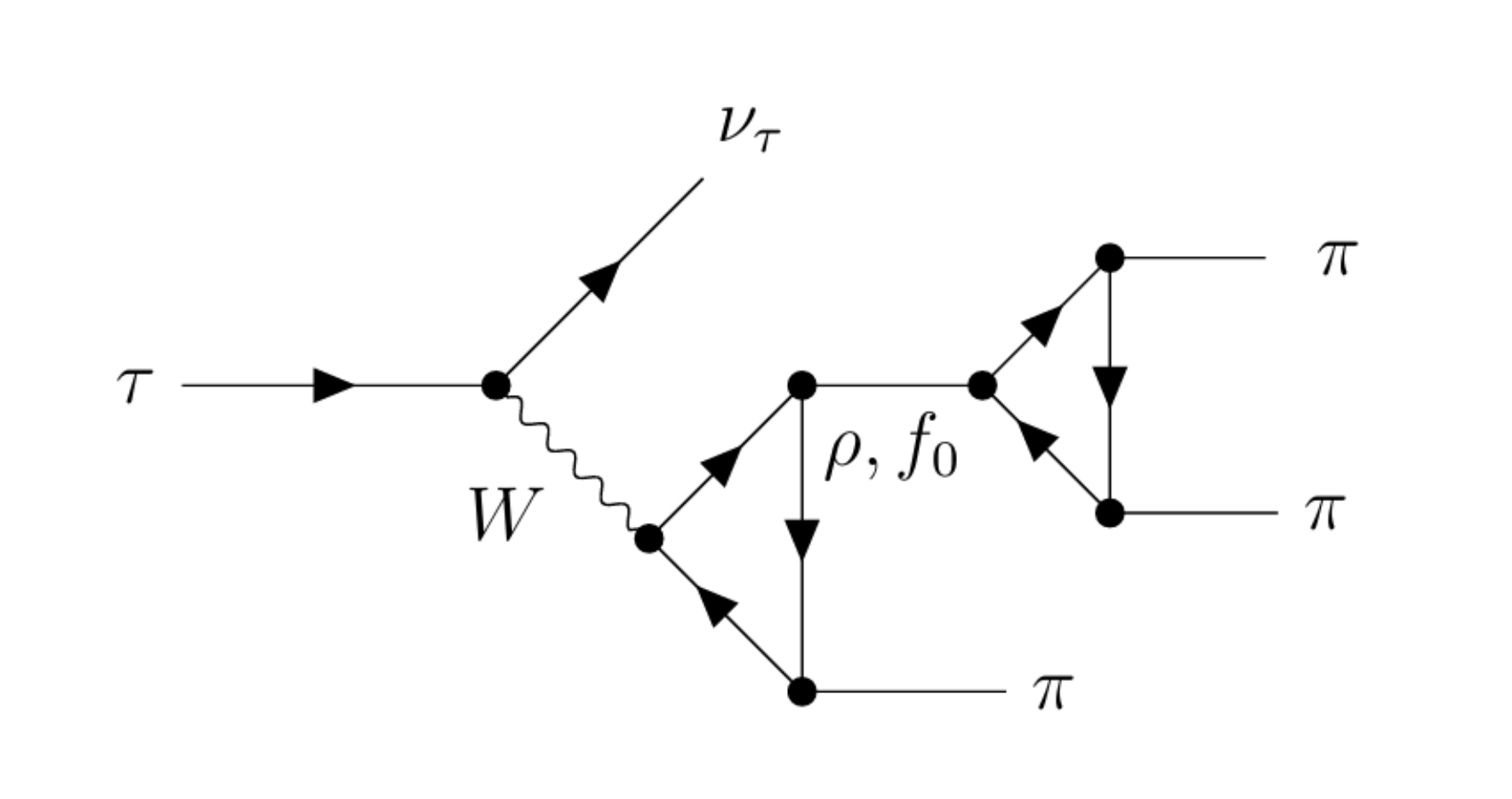}}
    \caption{The contact channel of the decay $\tau \to 3\pi \nu_\tau$.} 
    \label{diagram:3pi:1}
\end{figure}

\begin{figure}[h]
    \center{\includegraphics[scale = 0.5]{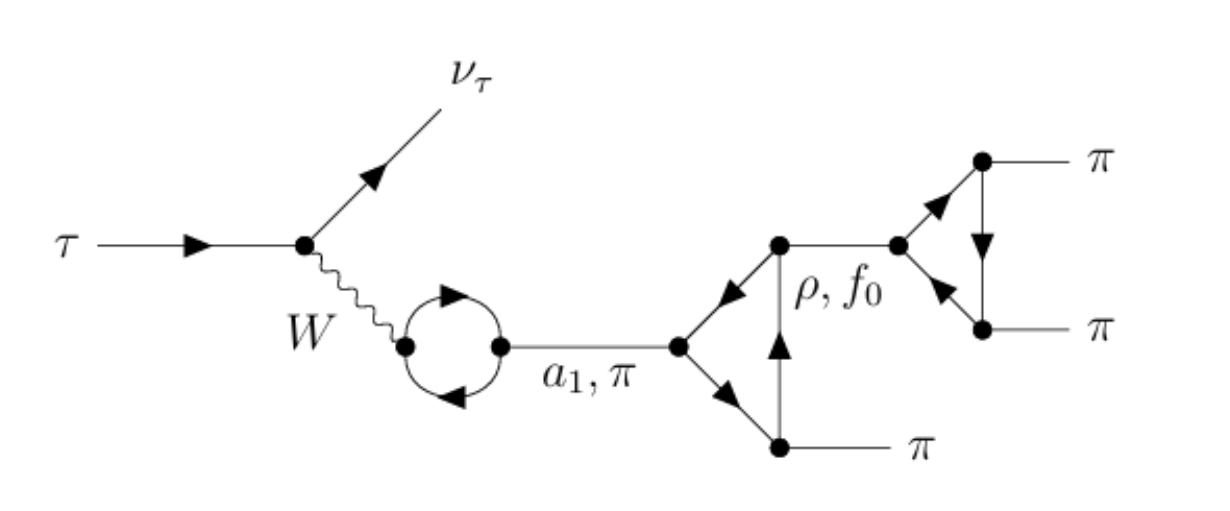}}
    \caption{Diagram of decay $\tau \to 3 \pi \nu_\tau$ with intermediate mesons.} 
    \label{diagram:3pi:2}
\end{figure}

The process $\tau \to 3\pi \nu_\tau$ is the most probable decay mode of the $\tau$ lepton into three mesons. 
It has been examined theoretically in numerous works \cite{Colangelo:1996hs,GomezDumm:2003ku,JPAC:2018zwp,Dumm:2009va,Nugent:2013hxa}.This decay was previously investigated within the NJL model in Ref.~\cite{Ivanov:1989qw}. Recently, this process has been analyzed using the NJL type model with refined parameters incorporating the contribution of the scalar meson $f_0(500)$~\cite{Volkov:2023skn,Volkov:2024wsu}.
Both the axial-vector and pseudoscalar channels were taken into account. In both channels, the $\rho(770)$ and $f_0(500)$ mesons were included as intermediate states. Experimental data from the CLEO collaboration indicate a significant contribution from an intermediate scalar meson in the decay $\tau \to \pi^-\pi^0\pi^0 \nu_\tau$~\cite{CLEO:1999rzk}. Diagrams describing the decay $\tau \to 3\pi \nu_\tau$ are presented in Figs.~\ref{diagram:3pi:1} and \ref{diagram:3pi:2}.

The amplitude for the decay $\tau \to 3\pi \nu_\tau$ can be presented in the following form~\cite{Volkov:2024wsu}:
\begin{eqnarray}
\label{amplitude:3pi}
    \mathcal{M}(\tau \to \pi^- \pi^0 \pi^0 \nu_\tau) & = & -i F_{\pi} G_{F} V_{ud} L_{\mu} \left\{ \mathcal{M}_{a_1\rho} + \mathcal{M}_{\pi\rho} + \mathcal{M}_{a_1f_0} + \mathcal{M}_{\pi f_0} \right\}^{\mu},
\end{eqnarray}
where $L_\mu$ is the lepton current, $F_\pi$ is the weak pion decay constant. The first and third terms in curly brackets correspond to the axial vector channel. The second and fourth terms correspond to the pseudoscalar channel 
\begin{eqnarray}
    \mathcal{M}_{a_1\rho}^{\mu} & = & Z_\pi g^2_\rho \left[ g_{\mu\nu} + \left((q^{2} - 6m_u^2)g^{\mu\nu} - q^{\mu}q^{\nu} \right) BW_{a_1}^q \right] BW_{\rho}^{p_{\pi^-} + p_{\pi^0}^{(1)}} (p_{\pi^-} - p^{(1)}_{\pi^0})_\nu + \left(p^{(1)}_{\pi^0} \leftrightarrow p^{(2)}_{\pi^0} \right), \nonumber
\end{eqnarray}
\begin{eqnarray}
    \mathcal{M}_{\pi\rho}^{\mu} & = & g^2_\rho BW_{\pi}^q q_\mu {\left(q+ p^{(2)}_{\pi^-} \right)}_\nu {\left(p_{\pi^-} - p^{(1)}_{\pi^0} \right)}_\nu BW_{\rho}^{p_{\pi^-} + p_{\pi^0}^{(1)}} + \left(p^{(1)}_{\pi^0} \leftrightarrow p^{(2)}_{\pi^0} \right), 
\end{eqnarray}
\begin{eqnarray}
    \mathcal{M}_{a_1f_0}^{\mu} & = & 4 Z_\pi^2 g^2_{{f_0}_u} \cos^2\bar{\phi} \left[ g_{\mu\nu} + \left((q^{2} - 6m_u^2)g^{\mu\nu} - q^{\mu}q^{\nu} \right) BW_{a_1}^q \right] BW_{f_0}^{p_{\pi^0}^{(1)} + p_{\pi^0}^{(2)}} (p_{\pi^-} - p^{(1)}_{\pi^0} - p^{(2)}_{\pi^0})_\nu,\nonumber
\end{eqnarray}
\begin{eqnarray}
    \mathcal{M}_{\pi f_0}^{\mu} & = & 16 Z_\pi^2 m_u g^2_{{f_0}_u} \cos^2\bar{\phi} q^\mu BW_{\pi}^q BW_{f_0}^{p_{\pi^0}^{(1)} + p_{\pi^0}^{(2)}},\nonumber
\end{eqnarray}
where $q = p_{\pi^-} + p_{\pi^0}^{(1)} + p_{\pi^0}^{(2)}$ is the momentum of the meson in the first intermediate state.

Contact contributions are included in the axial vector channels. Intermediate states are described by Breit-Wigner propagators:
\begin{eqnarray}
    BW_{meson}^q = \frac{1}{M_{meson}^2 - q^2 - i\sqrt{q^2}\Gamma_{meson}},
\end{eqnarray}
where the masses and widths of mesons are taken from the Particle Data Group \cite{ParticleDataGroup:2026mpi}.

The partial width for this decay obtained using the amplitude given above is in satisfactory agreement with the experimental data within the limits of experimental and theoretical uncertainty
\begin{eqnarray}
    Br(\tau \to \pi^- \pi^0 \pi^0 \nu_\tau)_{NJL} & = & (9.15 \pm 1.37) \%, \textrm{ \cite{Volkov:2024wsu}} \nonumber\\
    Br(\tau \to \pi^- \pi^0 \pi^0 \nu_\tau)_{exp} & = & (9.26 \pm 0.10) \% \textrm{ \cite{ParticleDataGroup:2026mpi}}.
\end{eqnarray}

\begin{table}[h!]
\begin{center}
\begin{tabular}{ccc}
\hline
Channels of the decay &  $B$ fractions (\%) & CLEO II \cite{CLEO:1999rzk} \\
\hline
$\rho\pi$ 	   & 60.0                &  $68.11$\\
$f_0(500)\pi$  & 12.8                &   $16.18 \pm 3.85 $ \\
\hline
\end{tabular}
\end{center}
\caption{Individual contributions from channels involving vector and scalar mesons. The partial widths are normalized to the total partial width of the decay $\tau \to \pi^-\pi^0\pi^0 \nu_\tau$. The sum of the channels does not equal $100\%$ due to interference between the contributions.}
\label{tab:3pi}
\end{table} 

\begin{figure}[h]
    \center{\includegraphics[scale = 0.7]{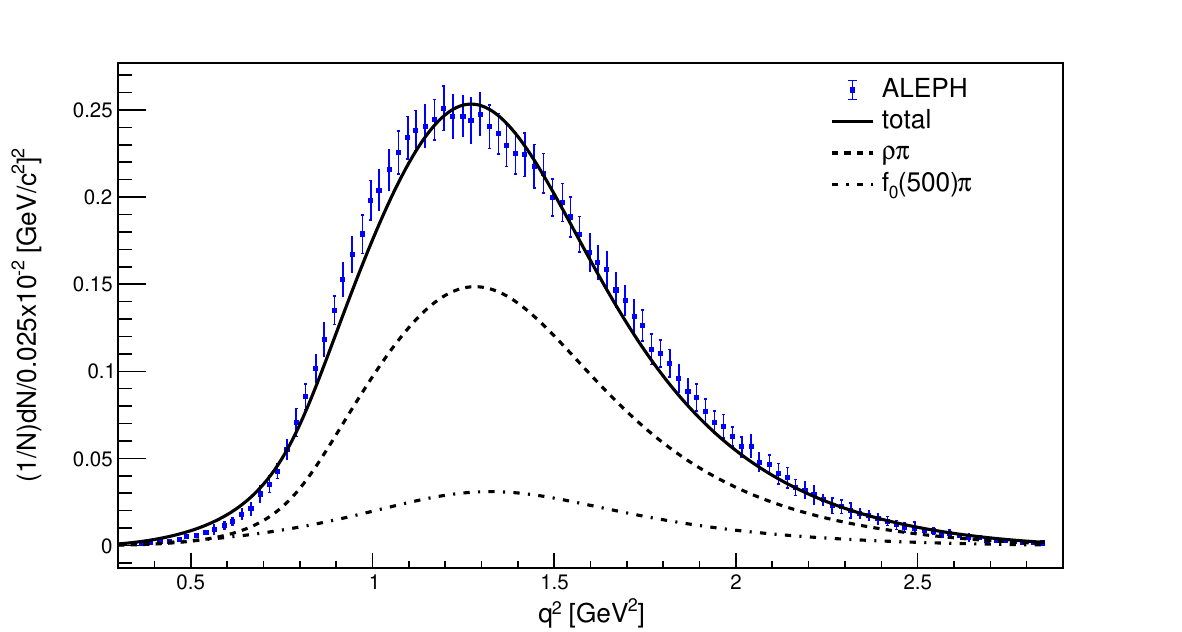}}
    \caption{The figure shows the model predictions for the three-pion invariant mass distribution ($q^2=M^2_{inv.}$) in the decay $\tau \to \pi^- 2\pi^0\nu_\tau$ along with a comparison to ALEPH data \cite{ALEPH:2005qgp}. In this figure, the solid line corresponds to the inclusion of all channels in the amplitude (\ref{amplitude:3pi}). The individual contributions from the $\rho\pi$ and $f_0(500)\pi$ channels are also presented.} 
    \label{diagram:3pi:3}
\end{figure}

The performed calculations for the decay $\tau \to \pi^-\pi^0\pi^0 \nu_\tau$ within the NJL model are in satisfactory agreement with experimental results (see Table \ref{tab:3pi}). In this process, the interference between channels involving intermediate $\rho$ and $f_0(500)$ mesons plays an important role.
It should be noted that contributions from "box" diagrams were not included in the calculation of the $\tau \to \pi^-\pi^0\pi^0 \nu_\tau$ decay, as it was demonstrated in \cite{K:2023kgj,Volkov:2023pmy} that these contributions are negligibly small. The NJL model predictions for the invariant mass distribution of the three pions in the $\tau \to \pi^- 2\pi^0\nu_\tau$ decay, along with a comparison to ALEPH data \cite{ALEPH:2005qgp}, are presented in Fig. \ref{diagram:3pi:3}.

The decay of $\tau \to 3\pi \nu_\tau$ has previously was studied within the framework of various theoretical approaches \cite{Colangelo:1996hs,GomezDumm:2003ku,JPAC:2018zwp,Dumm:2009va,Nugent:2013hxa}. In particular, we can note the work \cite{Nugent:2013hxa} where the decay $\tau \to \pi^- 2\pi^0\nu_\tau$ was studied taking into account the contribution of the $f_0(500)\pi$ channel, and a theoretical estimate was obtained $Br(\tau \to \pi^- 2\pi^0\nu_\tau) = 9.34\%$. Our results do not contradict these results obtained in the framework of the chiral Lagrangians with resonances.


The following $\tau$ decays with the production of three pseudoscalar mesons occur with a probability of $10^{-3}$: $\tau \to \eta\pi\pi\nu_\tau$, $\tau \to K \pi\pi\nu_\tau$ and $\tau \to K K \pi\nu_\tau$.
In the NJL model, $\tau \to\pi\pi \eta( \eta')\nu_\tau$ decays were described in the original work~\cite{Volkov:2013zba}, as well as in the review work \cite{Volkov:2017arr} where the partial widths $Br(\tau \to \pi\pi\eta\nu_\tau) =  1.46 \times 10^{-3}$ and $Br(\tau \to \pi\pi\eta'\nu_\tau) = 0.9 \times 10^{-6}$ are obtained.
The calculations showed that in decays involving the production of one and two $\eta$ mesons, an important contribution is given by a channel with intermediate excited mesons $\rho'$ and $a'_1$. At the same time, for the remaining decays with three pseudoscalar mesons it is sufficient to take into account the channels with intermediate mesons in the ground state, and intermediate excited mesons introduce only minor corrections to the decay widths.
Taking into account excited mesons requires the use of an extended version of the NJL model whereas the standard NJL model was used to describe mesons in the ground state. In this work, all decays will be described in the standard NJL model. Therefore, for decays involving poins and $\eta(\eta')$ mesons, we will limit ourselves to presenting the decay widths obtained in the extended model: $Br(\tau \to \pi\eta\eta\nu_\tau) = 6.0 \times 10^{-6}$ and $Br(\tau \to \pi\eta\eta'\nu_\tau) = 4.0 \times 10^{-7}$ \cite{Volkov:2025acj}.


\section{$\tau \to K\pi \pi \nu_\tau$}
Consider the decay $\tau \to K\pi \pi \nu_\tau$ with various charge combinations of the mesons in the final state: $\tau^- \to K^- \pi^+ \pi^- \nu_\tau$, $\tau^- \to K^- \pi^0 \pi^0 \nu_\tau$, and $\tau^- \to \bar{K}^0 \pi^- \pi^0\nu_\tau$.
Regarding experimental studies, the first experiments on the decay $\tau^- \to K^- \pi^+ \pi^- \nu_\tau$ were conducted in the late 1990s \cite{CLEO:1998cuo}. In the early 2000s, the CLEO and OPAL collaborations measured the branching fractions for this decay obtained $Br(\tau^- \to K^- \pi^+ \pi^- \nu_\tau) = (3.84 \pm 0.38) \times 10^{-3}$ \cite{CLEO:2003dfk} and $Br(\tau^- \to K^- \pi^+ \pi^- \nu_\tau) = (4.15 \pm 0.53) \times 10^{-3}$ \cite{OPAL:2004icu}, respectively.

Recently measured partial widths by the BaBar collaboration \cite{BaBar:2007chl} turn out to be significantly lower than the values of most previous measurements $Br(\tau^- \to K^- \pi^+ \pi^- \nu_\tau)= (2.73 \pm 0.09)\times 10^{-3}$. At the same time, the Belle collaboration presented the value $Br(\tau^- \to K^- \pi^+ \pi^- \nu_\tau)= (3.30 \pm 0.17)\times 10^{-3}$ \cite{Belle:2010fal} for the decay branching fractions. There is a scatter in the measured central values of the partial widths of the decays. The average value in the PDG for this decay is $Br(\tau^- \to K^- \pi^+ \pi^- \nu_\tau)= (3.45 \pm 0.07)\times 10^{-3}$ \cite{ParticleDataGroup:2026mpi}. This discrepancy in experimental data for the charged decay mode makes it particularly interesting to conduct theoretical studies of such decays. At the same time, experiments carried out by the Belle collaboration in 2014 for the decay of $\tau^- \to \bar{K}^0 \pi^- \pi^0 \nu_\tau$ \cite{Belle:2014mfl} confirmed the relatively old results obtained in the works \cite{ALEPH:1997trn, ALEPH:1999jxs}.

\begin{figure}[h]
    \center{\includegraphics[scale = 0.5]{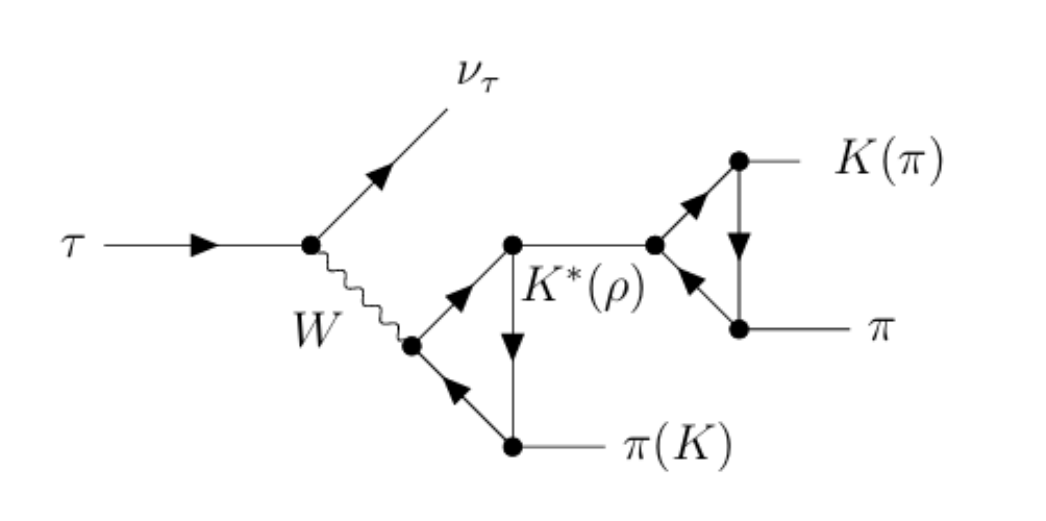}}
    \caption{The contact channel diagram of $\tau \to K^* \pi, K \rho \to K \pi \pi \nu_\tau$.} 
    \label{diagram:Kpipi:1}
\end{figure}

\begin{figure}[h]
    \center{\includegraphics[scale = 0.5]{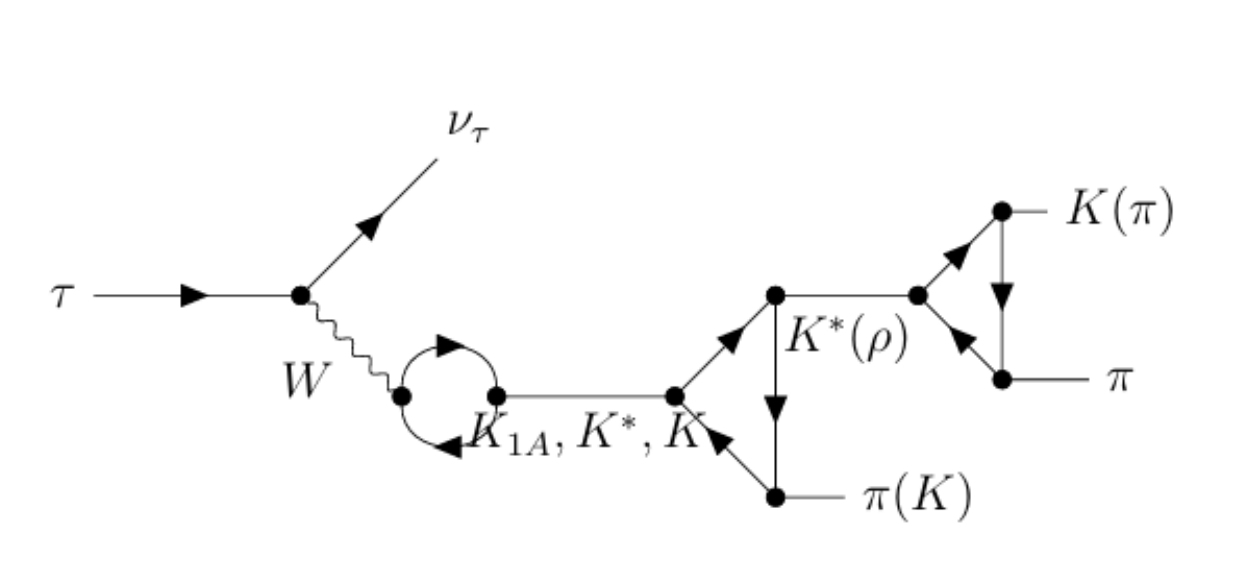}}
    \caption{Diagram with intermediate mesons describing decay $\tau \to K^* \pi, K \rho \to K \pi \pi \nu_\tau$.} 
    \label{diagram:Kpipi:2}
\end{figure}

Decay diagrams for the decay $\tau \to K\pi\pi$ are presented in Figs.~\ref{diagram:Kpipi:1} and \ref{diagram:Kpipi:2}~\cite{K:2023kgj}

The amplitude for all processes under consideration includes axial-vector, vector, and pseudoscalar channels which contain axial-vector, vector, and pseudoscalar mesons as the first resonances have the form ~\cite{K:2023kgj}:
\begin{equation}
\label{amplitude:Kpipi}
    \mathcal{M} = G_{F} V_{us} L_{\mu} \left\{\mathcal{M}_{A} + \mathcal{M}_{V} + \mathcal{M}_{P}\right\}^{\mu}.
\end{equation}

The individual contributions to the process $\tau \to \bar{K}^{0}\pi^{-}\pi^{0}\nu_{\tau}$ read~\cite{K:2023kgj}

\begin{eqnarray}
    \mathcal{M}_{A}^{\mu} & = & i\frac{3}{2\sqrt{2}} Z_{K} \frac{g_{\pi}^2}{g_{K}} \left[BW_{K_1(1270)}^q \sin{\alpha} + BW_{K_1(1400)}^q \cos{\alpha}\right]\left[g^{\mu\nu}h_{A} - q^{\mu}q^{\nu}\right] \nonumber\\
    && \times\left\{\frac{(m_{s} + m_{u})}{Z_{\pi}}BW_{\rho^-}^{p_{\pi^-} + p_{\pi^0}}\left(p_{\pi^-} - p_{\pi^0}\right)_{\nu} + m_{s}BW_{\bar{K}^{*0}}^{p_K + p_{\pi^0}}\left(\frac{p_{K}}{Z_{K_{1}}} - \frac{p_{\pi^0}}{Z_{a_{1}}}\right)_{\nu}\right. \nonumber\\
    && \left.+ m_{s}BW_{K^{*-}}^{p_K + p_{\pi^-}}\left(\frac{p_{\pi^-}}{Z_{a_{1}}} - \frac{p_{K}}{Z_{K_{1}}}\right)_{\nu}\right\}, \nonumber\\
    \mathcal{M}_{V}^{\mu} & = & 6\sqrt{2} g_{K}g_{\pi}^{2} I_{c} h_{V} BW_{K^{*}}^q \left\{\frac{4}{Z_{\pi}}BW_{\rho}^{p_{\pi^-} + p_{\pi^0}} + \left(\frac{1}{Z_{a_{1}}} + \frac{1}{Z_{K_{1}}}\right) BW_{\bar{K}^{*0}}^{p_K + p_{\pi^0}} \right.\nonumber\\
    && \left.+ \left(\frac{1}{Z_{a_{1}}} + \frac{1}{Z_{K_{1}}}\right) BW_{K^{*-}}^{p_K + p_{\pi^-}} \right\} e^{\mu \nu \lambda \delta} p_{K\nu} p_{\pi^{-}\lambda} p_{\pi^{0}\delta}, \nonumber\\
    \mathcal{M}_{P}^{\mu} & = & i \frac{3\sqrt{2}}{4} Z_{K} \frac{g_{\pi}^2}{g_{K}} (m_{u} + m_{s}) BW_{K^-}^q q^{\mu} \left\{\frac{4}{Z_{K}Z_{\pi}}BW_{\rho^-}^{p_{\pi^-} + p_{\pi^0}}p_{K}^{\nu}\left(p_{\pi^-} - p_{\pi^0}\right)_{\nu} \right. \\
    && \left.+ BW_{\bar{K}^{*0}}^{p_K + p_{\pi^0}}\left(\frac{p_{\pi^-}}{Z_{a_{1}}} + \frac{q}{Z_{K_{1}}}\right)^{\nu}\left(\frac{p_{K}}{Z_{K_{1}}} - \frac{p_{\pi^0}}{Z_{a_{1}}}\right)_{\nu} + BW_{K^{*-}}^{p_K + p_{\pi^-}}\left(\frac{p_{\pi^0}}{Z_{a_{1}}} + \frac{q}{Z_{K_{1}}}\right)^{\nu}\left(\frac{p_{\pi^-}}{Z_{a_{1}}} - \frac{p_{K}}{Z_{K_{1}}}\right)_{\nu}\right\},\nonumber
\end{eqnarray}
where
\begin{eqnarray}
    Z_{a_{1}} = \left(1 - 3\frac{m_{u}(3m_{u} - m_{s})}{M_{a_{1}}^{2}}\right)^{-1}, \quad Z_{K_{1}} = \left(1 - 3\frac{m_{s}(m_{u} + m_{s})}{M_{K_{1A}}^{2}}\right)^{-1}
\end{eqnarray}
describe $\pi - a_{1}$ and $K - K_{1}$ transitions on external mesons.

The factors $h_{A}$ and $h_{V}$ take the form
\begin{eqnarray}
    h_{A} & = & M_{K_{1}}^{2} - i\sqrt{q^{2}}\Gamma_{K_{1}} - \frac{3}{2}(m_{s} + m_{u})^{2}, \nonumber\\
    h_{V} & = & M_{K^{*}}^{2} - i\sqrt{q^{2}}\Gamma_{K^{*}} - \frac{3}{2}(m_{s} - m_{u})^{2}.
\end{eqnarray}

A combination of convergent integrals arising in the vector channel
\begin{eqnarray}
    I_c = m_{u}\left[I_{21} + m_{u}(m_{s} - m_{u})I_{31}\right].
\end{eqnarray}

The process $\tau \to K^{-}\pi^{+}\pi^{-}\nu_{\tau}$ in contrast to $\tau \to \bar{K}^{0}\pi^{-}\pi^{0}\nu_{\tau}$ contains only two mesons as the second intermediate state~\cite{K:2023kgj}
\begin{eqnarray}
    \mathcal{M}_{A}^{\mu} & = & i\frac{3}{2} Z_{K} \frac{g_{\pi}^2}{g_{K}} \left[BW_{K_1(1270)}^q \sin{\alpha} + BW_{K_1(1400)}^q \cos{\alpha}\right]\left[g^{\mu\nu}h_{A} - q^{\mu}q^{\nu}\right] \nonumber\\
    && \times\left\{\frac{(m_{s} + m_{u})}{Z_{\pi}}BW_{\rho^0}^{p_{\pi^+} + p_{\pi^-}}\left(p_{\pi^+} - p_{\pi^-}\right)_{\nu} + 2m_{s}BW_{\bar{K}^{*0}}^{p_{\pi^+} + p_K}\left(\frac{p_{\pi^+}}{Z_{a_{1}}} - \frac{p_{K}}{Z_{K_{1}}}\right)_{\nu}\right\}, \nonumber\\
    \mathcal{M}_{V}^{\mu} & = & 12 g_{K}g_{\pi}^{2} I_{c} h_{V} BW_{K^{*-}}^q \left\{\frac{2}{Z_{\pi}}BW_{\rho^0}^{p_{\pi^+} + p_{\pi^-}} + \left(\frac{1}{Z_{a_{1}}} + \frac{1}{Z_{K_{1}}}\right) BW_{\bar{K}^{*0}}^{p_{\pi^+} + p_K} \right\} \nonumber\\
    && \times e^{\mu \nu \lambda \delta} p_{K\nu} p_{\pi^{+}\lambda} p_{\pi^{-}\delta}, \nonumber\\
    \mathcal{M}_{P}^{\mu} & = & i \frac{3}{2} Z_{K} \frac{g_{\pi}^2}{g_{K}} (m_{u} + m_{s}) BW_{K^-}^q q^{\mu} \left\{\frac{2}{Z_{K}Z_{\pi}}BW_{\rho^0}^{p_{\pi^+} + p_{\pi^-}}p_{K}^{\nu}\left(p_{\pi^+} - p_{\pi^-}\right)_{\nu} \right. \nonumber\\
    && \left.+ BW_{\bar{K}^{*0}}^{p_{\pi^+} + p_K}\left(\frac{p_{\pi^-}}{Z_{a_{1}}} + \frac{q}{Z_{K_{1}}}\right)^{\nu}\left(\frac{p_{\pi^+}}{Z_{a_{1}}} - \frac{p_{K}}{Z_{K_{1}}}\right)_{\nu}\right\}.
\end{eqnarray}

The $\tau \to K^{-}\pi^{0}\pi^{0}\nu_{\tau}$ process contains only the $K^{*-}$ meson as the second resonance~\cite{K:2023kgj}
\begin{eqnarray}
    \mathcal{M}_{A}^{\mu} & = & i\frac{3}{2} Z_{K} \frac{g_{\pi}^2}{g_{K}} \left[BW_{K_1(1270)}^q \sin{\alpha} + BW_{K_1(1400)}^q \cos{\alpha}\right]\left[g^{\mu\nu}h_{A} - q^{\mu}q^{\nu}\right] \nonumber\\
    && \times m_{s}BW_{K^{*-}}^{p_K + p_{\pi_0}^{(1)}}\left(\frac{p_{K}}{Z_{K_{1}}} - \frac{p_{\pi^0}^{(1)}}{Z_{a_{1}}}\right)_{\nu} + \left(p_{\pi^0}^{(1)} \leftrightarrow p_{\pi^0}^{(2)}\right), \nonumber\\
    \mathcal{M}_{V}^{\mu} & = & 6 g_{K}g_{\pi}^{2} I_{c} h_{V} BW_{K^{*-}}^q \left(\frac{1}{Z_{a_{1}}} + \frac{1}{Z_{K_{1}}}\right) BW_{K^{*-}}^{p_K + p_{\pi_0}^{(1)}} e^{\mu \nu \lambda \delta} p_{K\nu} p_{\pi^{0}\lambda}^{(2)} p_{\pi^{0}\delta}^{(1)} \nonumber\\
    && +  \left(p_{\pi^0}^{(1)} \leftrightarrow p_{\pi^0}^{(2)}\right), \nonumber\\
    \mathcal{M}_{P}^{\mu} & = & i \frac{3}{4} Z_{K} \frac{g_{\pi}^2}{g_{k}} (m_{u} + m_{s}) BW_{K^-}^q BW_{K^{*-}}^{p_K + p_{\pi_0}^{(1)}}q^{\mu}\left(\frac{p_{\pi^0}^{(2)}}{Z_{a_{1}}} + \frac{q}{Z_{K_{1}}}\right)^{\nu}\left(\frac{p_{\pi^0}^{(1)}}{Z_{a_{1}}} - \frac{p_{K}}{Z_{K_{1}}}\right)_{\nu} \nonumber\\
    && + \left(p_{\pi^0}^{(1)} \leftrightarrow p_{\pi^0}^{(2)}\right).
\end{eqnarray}
The identity of the final states was also taken into account here.
Numerical estimates of the results obtained for the processes $\tau \to K\pi\pi$ are presented in Table~\ref{tab:Kpipi}.

\begin{table}
	\caption{
    Model predictions for the branching fractions of decay $\tau \to K \pi\pi \nu_\tau$. Contributions from different channels are shown in separate lines. The line labeled $K_{1A}$ corresponds to the axial-vector channel. The line "Total" contains the aggregated results, accounting for the contributions from all intermediate channels.}
	\label{tab:Kpipi}       
	\begin{center}
		\begin{tabular}{cccccc}
			\hline\noalign{\smallskip}
			&\multicolumn{4}{c}{Br $(\times 10^{-3})$}\\
			\noalign{\smallskip}\hline\noalign{\smallskip}
			&\multicolumn{2}{c}{$\tau^- \to \bar{K}^0 \pi^- \pi^0 \nu_{\tau}$}&\multicolumn{2}{c}{$\tau^- \to K^- \pi^+ \pi^- \nu_{\tau}$} & $\tau^- \to K^- 2\pi^0 \nu_{\tau}$\\
			\noalign{\smallskip}\hline\noalign{\smallskip}
		Intermediate states	& $(K^* \pi)^-$ & $ (K\rho)^-$ & $(K^* \pi)^-$ & $ (K\rho)^-$ & $(K^* \pi)^-$ \\
			\noalign{\smallskip}\hline\noalign{\smallskip}
			$K_{1A}$	 	 & 2.66 		& 0.88		       & 2.56	      & 0.43   		& 0.68 \\
			$K^*$        	 & 0.12 		& 0.034 		   & 0.063		  & 0.017   	& 0.013  \\
			$K$   	     	 & 0.024 		& 0.028 		   & 0.021		  & 0.009   	& 0.006  \\	
			\noalign{\smallskip}\hline\noalign{\smallskip}
			Total~\cite{K:2023kgj}      	 & \multicolumn{2}{c}{$ 3. 70 \pm 0.55$} & \multicolumn{2}{c}{$ 3. 27 \pm 0.49$} & $0.68 \pm 0.10$ \\
            \noalign{\smallskip}\hline\noalign{\smallskip}
            Experiment & \multicolumn{2}{c}{$ 3. 82 \pm 0.13$} \cite{ParticleDataGroup:2026mpi} & \multicolumn{2}{c}{$ 3. 45 \pm 0.07$} \cite{ParticleDataGroup:2026mpi} & $0.65 \pm 0.22$ \cite{ParticleDataGroup:2026mpi} \\
            & \multicolumn{2}{c}{$ 3. 86 \pm 0.14$} \cite{Belle:2014mfl} & \multicolumn{2}{c}{$ 3.30 \pm 0.17$} \cite{Belle:2010fal} & \\
            & \multicolumn{2}{c}{} & \multicolumn{2}{c}{$ 2. 73 \pm 0.09$} \cite{BaBar:2007chl} \\
			\noalign{\smallskip}\hline
		\end{tabular}
	\end{center}
\end{table}

\section{$\tau \to K [\pi, K, \eta]\eta\nu_{\tau}$}

We extend this series of studies of $\tau$-lepton decays to processes containing both a kaon and an $\eta$-meson in the final state $\tau \to K^0 \pi^- \eta \nu_\tau$, $\tau \to K^- \pi^0 \eta \nu_\tau$, $\tau \to K^- K^0 \eta \nu_\tau$ and $\tau \to K^- \eta \eta \nu_\tau$ within the framework of the NJL model.

In decays involving the $\eta$ meson, it is necessary to take into account the mixing of the light $u$ and $d$ quarks with the heavier $s$ quark that arises when the gluon anomaly is taken into consideration. In the NJL model, such mixing is well described by the 't Hooft interaction~\cite{tHooft:1976rip, Volkov:1998ax}. 

The processes under consideration involve both strange kaons and $\eta$-mesons, in the description of which chiral symmetry breaking plays an important role. This is partly why these processes are not yet sufficiently understood from a theoretical point of view.
From an experimental perspective, the Belle collaboration~\cite{Belle:2008jjb} has presented data with higher statistics than those in previous measurements~\cite{ALEPH:1996kok,CLEO:1998hhw}.

The decay diagrams contain two intermediate states. An axial-vector, vector, or pseudoscalar meson can be considered as the first intermediate state. Only vector mesons can serve as the second intermediate resonance. Furthermore, contact diagrams are possible in which the W-boson does not produce a first intermediate resonance but instead decays directly into two mesonic states. Since the contact diagram contains both vector and axial-vector parts, the contact contributions can be incorporated into the corresponding axial-vector and vector channels.
Decays are described by the amplitude (\ref{amplitude:Kpipi}). The contributions of the channels to the decay $\tau \to K^- \pi^0 \eta \nu_\tau$ read~\cite{Volkov:2023pmy}

\begin{eqnarray}
    \mathcal{M}_{A}^{\mu} & = & -i\frac{3}{2} m_{s} Z_{K} \frac{g_{\pi}}{g_{K}} \left[\left(g^{\mu\nu}h_{K_1(1270)} - q^{\mu}q^{\nu}\right)BW_{K_1(1270)}^{q} \sin^2{\alpha} \right.\nonumber\\
    && \left. + \left(g^{\mu\nu}h_{K_1(1400)} - q^{\mu}q^{\nu}\right)BW_{K_1(1400)}^{q} \cos^2{\alpha}\right] \nonumber\\
    && \times\left\{\left[ g_{\eta^u}\sin{\bar{\theta}} +\sqrt{2} g_{\eta^s} \cos{\bar{\theta}}\right]BW_{K^{*-}}^{q_{K\eta}}\left(\frac{1}{Z_{\eta}}p_{K} - p_{\eta}\right)_{\nu} \right. \nonumber\\
    && \left.+ \left[ g_{\eta^u}\sin{\bar{\theta}} +\sqrt{2} \frac{m_u}{m_s} g_{\eta^s} \cos{\bar{\theta}}\right]BW_{K^{*-}}^{q_{K\pi}}\left(\frac{1}{Z_{K_{1}}}p_{K} - \frac{1}{Z_{a_{1}}}p_{\pi}\right)_{\nu}\right\}, \nonumber\\
    \mathcal{M}_{V}^{\mu} & = & 6 m_u g_{\pi} g_K I_{cu} BW_{K^{*}}^{q} h_{K^*} \frac{1+ Z_{\eta}}{Z_{\eta}} e^{\mu \nu \lambda \delta} p_{\pi\nu} p_{K\lambda} p_{\eta\delta} \nonumber\\
    && \times\left\{\left[ g_{\eta^u}\sin{\bar{\theta}} +\sqrt{2} g_{\eta^s} \cos{\bar{\theta}}\right]BW_{K^{*-}}^{q_{K\eta}} - \left[ g_{\eta^u}\sin{\bar{\theta}} +\sqrt{2}  \frac{m_s}{m_u} \frac{I_{cs}}{I_{cu}} g_{\eta^s} \cos{\bar{\theta}}\right] BW_{K^{*-}}^{q_{K\pi}}\right\}, \nonumber\\
    \mathcal{M}_{P}^{\mu} & = & \frac{3}{4} (m_s + m_u) Z_K^2 \frac{g_{\pi}}{g_{K}}\left[ g_{\eta^u}\sin{\bar{\theta}} +\sqrt{2} g_{\eta^s} \cos{\bar{\theta}}\right] q^{\mu} BW_{K}^{q} \nonumber\\
    && \times\left\{BW_{K^{*-}}^{q_{K\eta}}\left(\frac{1}{Z_{K_{1}}}q + \frac{1}{Z_{a_{1}}}p_{\pi}\right)^{\nu}\left(\frac{1}{Z_{\eta}}p_{K} - p_{\eta}\right)_{\nu} \right. \nonumber\\
    && \left.+ BW_{K^{*-}}^{q_{K\pi}}\left(\frac{1}{Z_{\eta}}q + p_{\eta}\right)^{\nu}\left(\frac{1}{Z_{K_{1}}}p_{K} - \frac{1}{Z_{a_{1}}}p_{\pi}\right)_{\nu}\right\},
\end{eqnarray}
where $p_K$, $p_{\pi}$, $p_{\eta}$ are the momenta of mesons in the final state, $q_{K\pi} = p_K + p_{\pi}$, $q_{K\eta} = p_K + p_{\eta}$, $q = p_K + p_{\pi} + p_{\eta}$,
\begin{eqnarray}
    & Z_{\eta} = \left(1 - 3\frac{m_s g_{\eta_u} \sin{\bar{\theta}} + \sqrt{2} m_u g_{\eta_s} \cos{\bar{\theta}} }{g_{\eta_u} \sin{\bar{\theta}} + \sqrt{2} g_{\eta_s} \cos{\bar{\theta}}} 
    \frac{m_s + m_u }{M^2_{K_{1A}}}\right)^{-1}.&
\end{eqnarray}

The factors $h_{K_1}$ and $h_{K^*}$ arise from the sum of diagrams involving intermediate mesons and the corresponding parts of contact diagrams
\begin{eqnarray}
    h_{K_1} & = & M^2_{K_1} - i\sqrt{q^{2}}\Gamma_{K_1} - \frac{3}{2} \left(m_s + m_u\right)^2, \nonumber\\
    h_{K^*} & = & M^2_{K^*} - i\sqrt{q^{2}}\Gamma_{K^*} -\frac{3}{2} \left(m_s - m_u\right)^2.
\end{eqnarray}

In the vector channel, combinations of convergent integrals appear
\begin{eqnarray}
    I_{cu} & = & I_{21} + m_{u}(m_{s} - m_{u})I_{31}, \nonumber\\
    I_{cs} & = & I_{12} - m_{s}(m_{s} - m_{u})I_{13},
\end{eqnarray}

The branching fraction for this process calculated using this amplitude takes the value~\cite{Volkov:2023pmy}
\begin{eqnarray}
    Br(\tau \to K^- \pi^0 \eta \nu_{\tau}) = (3.9 \pm 0.7) \times 10^{-5}
\end{eqnarray}

This result within the model uncertainty is consistent with the experimental value~\cite{ParticleDataGroup:2026mpi}
\begin{eqnarray}
    Br(\tau \to K^- \pi^0 \eta \nu_{\tau})_{exp} = (4.8 \pm 1.2) \times 10^{-5}.
\end{eqnarray}

The amplitude for the process $\tau \to \bar{K}^0 \pi^- \eta \nu_{\tau}$ is essentially identical to the amplitude for the process $\tau \to K^- \pi^0 \eta \nu_{\tau}$ with the sole difference being the inclusion of an additional factor of $\sqrt{2}$. Furthermore, in one of the subprocesses the neutral meson $K^{*0}$ acts as a second intermediate resonance. As a result, one can obtain a value for the branching fraction of this process~\cite{Volkov:2023pmy}
\begin{eqnarray}
    Br(\tau \to \bar{K}^0 \pi^- \eta \nu_{\tau}) = (7.8 \pm 1.3) \times 10^{-5}.
\end{eqnarray}

This result is also consistent with experimental data, within the limits of theoretical and experimental uncertainty~\cite{ParticleDataGroup:2026mpi}
\begin{eqnarray}
    Br(\tau \to \bar{K}^0 \pi^- \eta \nu_{\tau})_{exp} = (9.4 \pm 1.5) \times 10^{-5}.
\end{eqnarray}

The amplitude for the process $\tau \to K^- K^0 \eta \nu_{\tau}$ can be expressed as (\ref{amplitude:Kpipi}).
Then the corresponding contributions take the form~\cite{Volkov:2023pmy}

\begin{eqnarray}
\label{contributions_KKeta}
    \mathcal{M}_{A}^{\mu} & = & i\frac{3\sqrt{2}}{4}(3m_u -m_s) Z_{K} \frac{V_{ud}}{V_{us}} \left[ g_{\eta_u}\sin{\bar{\theta}} +\sqrt{2} g_{\eta_s}\cos{\bar{\theta}}\right] BW_{a_1}^{q} \left[g^{\mu\nu}h_{a_1} - q^{\mu}q^{\nu}\right] 
    \nonumber\\    
    && \times\left\{
    BW_{K^{*-}}^{p_{K^-} + p_\eta}\left(\frac{1}{Z_{\eta}} p_{K^-} - p_{\eta} \right)_{\nu} +
    BW_{K^{*0}}^{p_{K^0} + p_{\eta}}\left(\frac{1}{Z_{\eta}} p_{K^0} - p_{\eta} \right)_{\nu}    
    \right\}, \nonumber\\
    \mathcal{M}_{V}^{\mu} & = & \sqrt{2} Z_K g^2_{K^*} \frac{V_{ud}}{V_{us}} m_u I_{cu} h_{\rho} \left[ g_{\eta_u}\sin{\bar{\theta}} +\sqrt{2} g_{\eta_s}\cos{\bar{\theta}}\right] \frac{1+ Z_{\eta_1}}{Z_{\eta_1}} BW_{\rho}^q 
   \left\{ BW_{K^{*-}}^{p_{K^-} + p_\eta} + BW_{K^{*0}}^{p_{K^0} + p_{\eta}} \right\} 
    \nonumber\\
    && \times e^{\mu \nu \lambda \delta} p_{K^-\nu} p_{K^{0}\lambda} p_{\eta\delta}, \nonumber\\
    \mathcal{M}_{P}^{\mu} & = & i \frac{3\sqrt{2}}{2} m_u \frac{V_{ud}}{V_{us}} Z_K \left[ g_{\eta_u}\sin{\bar{\theta}} +\sqrt{2} g_{\eta_s}\cos{\bar{\theta}}\right] q_\mu \nonumber \\
     && \times\left\{
    BW_{K^{*-}}^{p_{K^-} + p_\eta} {\left( \frac{1}{Z_{K_1}}p_{K^0} +  \frac{1}{Z_{a_1}}q \right)}_{\nu} \left(\frac{1}{Z_{\eta}} p_{K^-} - p_{\eta} \right)_{\nu} \right.\nonumber\\
    && \left.+ BW_{K^{*0}}^{p_{K^0} + p_{\eta}} {\left( \frac{1}{Z_{K_1}}p_{K^-} + \frac{1}{Z_{a_1}}q \right)}_{\nu} \left(\frac{1}{Z_{\eta}} p_{K^0} - p_{\eta} \right)_{\nu},    
    \right\}
\end{eqnarray}
where
\begin{eqnarray}
    h_{a_1} & = & M^2_{a_1} - i\sqrt{q^{2}}\Gamma_{a_1} - 6 m^2_u, \nonumber\\
    h_{\rho} & = & M^2_{\rho} - i\sqrt{q^{2}}\Gamma_{\rho}.
\end{eqnarray}

Using the amplitude obtained, we derive the following estimate for the branching fraction of $\tau \to K K \eta \nu_{\tau}$~\cite{Volkov:2023pmy}    
\begin{eqnarray}
    Br(\tau \to K K^- \eta \nu_{\tau}) = (1.6 \pm 0.2) \times 10^{-6}.
\end{eqnarray}

This result does not exceed the experimental limit for the branching fraction~\cite{ParticleDataGroup:2026mpi}
\begin{eqnarray}
    Br(\tau \to K K^- \eta \nu_{\tau})_{exp} < 9.0 \times 10^{-6}.
\end{eqnarray}

Individual contributions to the amplitude of the decay $\tau \to K \eta \eta \nu_{\tau}$ take the following form~\cite{Volkov:2023pmy}:
\begin{eqnarray}
    \mathcal{M}_{A}^{\mu} & = &- i \frac{3}{2}\frac{Z_K}{g_K} m_s \left( g_{\eta^u}\sin{\bar{\theta}} +\sqrt{2} \frac{m_u}{m_s} g_{\eta^s} \cos{\bar{\theta}}\right) \left( g_{\eta_u} \sin{\bar{\theta}} + \sqrt{2} g_{\eta_s} \cos{\bar{\theta}}\right)
        \nonumber\\   
    && \times \left[ \left( g^{\mu\nu} h_{K_1(1270)} - q^\mu q^\nu \right)BW_{K_1(1270)}^{q} \sin^2{\alpha} + \left( g^{\mu\nu} h_{K_1(1400)} - q^\mu q^\nu \right) BW_{K_1(1400)}^{q} \cos^2{\alpha}\right]   
    \nonumber\\   
    && \times BW^{qK\eta}_{K^{*-}} \left(\frac{1}{Z_{\eta_1}} p_{K^-} - p^{(1)}_{\eta} \right)_{\nu}
    + \left( p^{(1)}_{\eta} \leftrightarrow p^{(2)}_{\eta} \right)   
    , \nonumber\\
    \mathcal{M}_{V}^{\mu} & = & 6 g_K m_u I_{cu} \left( g_{\eta^u}\sin{\bar{\theta}} +\sqrt{2}  \frac{m_s}{m_u} \frac{I_{cs}}{I_{cu}} g_{\eta^s} \cos{\bar{\theta}}\right) \left( g_{\eta_u} \sin{\bar{\theta}} + \sqrt{2} g_{\eta_s} \cos{\bar{\theta}}\right) \frac{Z_{\eta} +1}{Z_{\eta}}
BW^q_{K^*} h_{K^*} BW^{qK\eta}_{K^{*-}} 
      \nonumber\\   
    && \times e^{\mu \nu \lambda \delta} p^{(1)}_{\eta \nu} p_{K^-\lambda} p^{(2)}_{\eta\delta} + \left( p^{(1)}_{\eta} \leftrightarrow p^{(2)}_{\eta} \right),
  \nonumber\\
    \mathcal{M}_{P}^{\mu} & = & \frac{3}{4} (m_s + m_u) \frac{Z^2_K}{g_K} {\left( g_{\eta_u} \sin{\bar{\theta}} + \sqrt{2} g_{\eta_s} \cos{\bar{\theta}}\right)}^2  q_\mu BW_K^{q} BW^{qK\eta}_{K^{*-}} {\left( \frac{1}{Z_\eta}q + p^{(1)}_\eta \right)}_\nu {\left( \frac{1}{Z_\eta}p_K - p^{(2)}_\eta \right)}_\nu \nonumber\\
    &&+\left( p^{(1)}_{\eta} \leftrightarrow p^{(2)}_{\eta} \right).
\end{eqnarray} 

The estimate obtained for the total branching fraction of $\tau \to K\eta\eta\nu_\tau$ in the NJL model~\cite{Volkov:2023pmy}
\begin{eqnarray}
    Br(\tau \to K \eta \eta \nu_{\tau}) = 1.0 \times 10^{-8}.
\end{eqnarray}

The model prediction for the decay $\tau \to K\eta\eta\nu_\tau$ also does not exceed the experimental limit on the branching fraction~\cite{ParticleDataGroup:2026mpi}
\begin{eqnarray}
    Br(\tau \to K \eta \eta \nu_{\tau})_{exp} < 3.0 \times 10^{-6}.
\end{eqnarray}

\section{$\tau \to K K \pi$}
Experimental measurements of the partial widths of $\tau \to K K \pi$ decays are carried out by many collaborations~\cite{CLEO:1996rit,ALEPH:1997trn,ALEPH:1997cgu,ALEPH:1999jxs,CLEO:2003dfk,BaBar:2007chl,Belle:2010fal,Belle:2014mfl}. A theoretical description of these decays in the NJL model was given in the work~\cite{Volkov:2024jnv}. In the previously examined decays, the scalar meson gave an insignificant contribution. Our study has shown that the inclusion of scalar mesons as intermediate states is essential for the decays $\tau \to K K \pi$.

\begin{figure}[h]
    \center{\includegraphics[scale = 0.5]{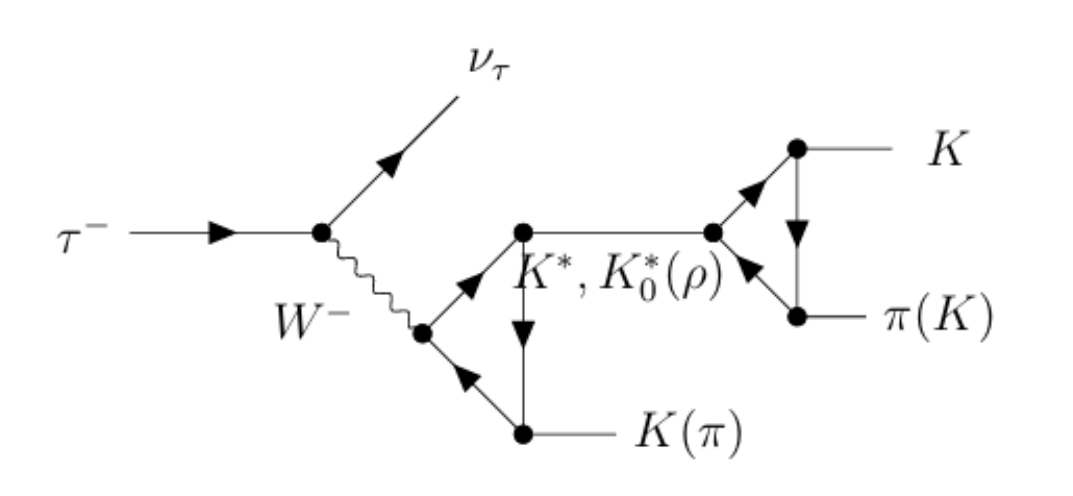}}
    \caption{Contact diagram of the decay $\tau \to K K \pi  \nu_\tau$.} 
    \label{diagram:KKpi:1}
\end{figure}

\begin{figure}[h]
    \center{\includegraphics[scale = 0.5]{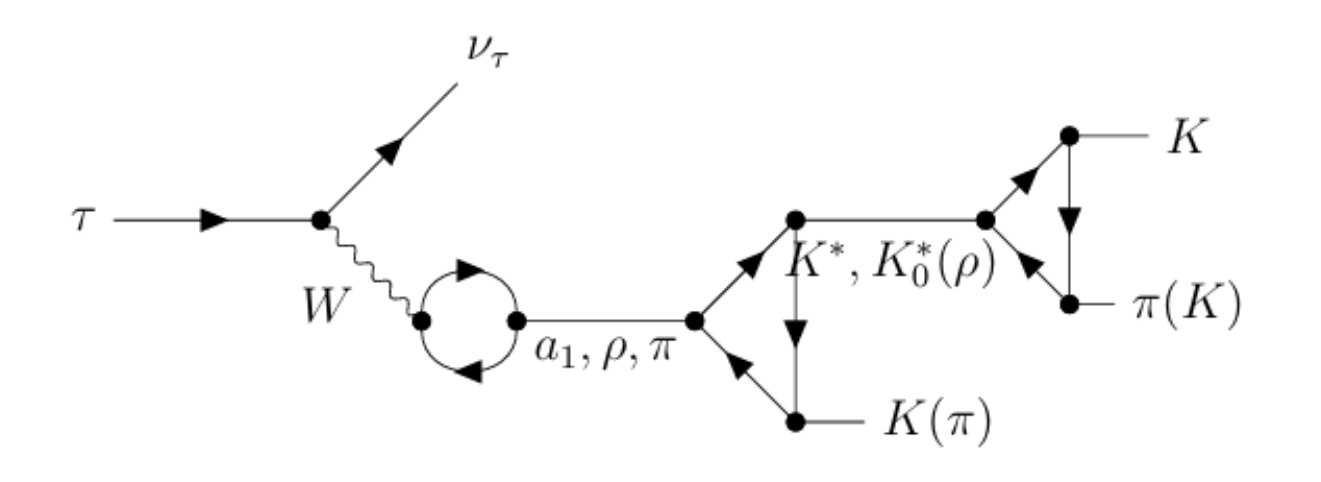}}
    \caption{Decay diagram for $\tau \to K K \pi \nu_\tau$ involving intermediate mesons.} 
    \label{diagram:KKpi:2}
\end{figure}

Decay diagrams for $\tau \to K K \pi$ are shown in Figs~\ref{diagram:KKpi:1} and \ref{diagram:KKpi:2} ~\cite{Volkov:2024jnv}

The decay amplitude $\tau \to K^-K^0\pi^0\nu_{\tau}$ in the NJL model takes the following form:
\begin{eqnarray}
    \mathcal{M} = G_{F} V_{ud} F_{\pi} g_{\rho}^2 L_{\mu} \left\{\mathcal{M}_{A} + \mathcal{M}_{V} + \mathcal{M}_{P}\right\}^{\mu}.
\end{eqnarray}

Each channel comprises a set of sub-processes in which vector or scalar mesons act as second intermediate resonances~\cite{Volkov:2024jnv}
\begin{eqnarray}
\label{contributions}
    \mathcal{M}_{A}^{\mu} & = & -i\frac{\sqrt{2}}{2} Z_{\pi} BW_{a_1}^q \left[g^{\mu\nu}h_{a_1} - q^{\mu}q^{\nu}\right] \nonumber\\
    && \times\left\{\left(p_{K^0} - p_{K^-}\right)_{\nu}BW_{\rho^-}^s + \frac{Z_K}{4} \left(3 - \frac{m_s}{m_u}\right)\left(\frac{p_{\pi}}{Z_{a_{1}}} - \frac{p_{K^-}}{Z_{K_{1}}}\right)_{\nu}BW_{K^{*-}}^u \right.\nonumber\\
    && \left. - \frac{Z_K}{4} \left(3 - \frac{m_s}{m_u}\right)\left(\frac{p_{\pi}}{Z_{a_{1}}} - \frac{p_{K^0}}{Z_{K_{1}}}\right)_{\nu}BW_{K^{*0}}^t \right. \nonumber\\
    && \left. + \frac{Z_K}{3} \frac{m_s}{m_u}\left[\left(p_{K^0} - p_{K^-} - p_{\pi}\right)_{\nu}BW_{K_{0}^{*-}}^u - \left(p_{K^-} - p_{K^0} - p_{\pi}\right)_{\nu}BW_{K_{0}^{*0}}^t\right]\right\}, \nonumber\\
    \mathcal{M}_{V}^{\mu} & = & \sqrt{2} g_{K}^2 Z_{\pi} \left(\frac{1}{Z_{a_{1}}} + \frac{1}{Z_{K_{1}}}\right) I_{c} h_{\rho} BW_{\rho}^q \left(BW_{K^{*-}}^u - BW_{K^{*0}}^t \right)  e^{\mu \nu \lambda \delta} p_{\pi \nu} p_{K^{0}\lambda} p_{K^{-}\delta}, \nonumber\\
    \mathcal{M}_{P}^{\mu} & = & -i \sqrt{2} BW_{\pi}^q q^{\mu} \left\{p_{\pi}^\nu \left(p_{K^0} - p_{K^-}\right)_{\nu}BW_{\rho^-}^s \right. \nonumber\\
    && + \frac{Z_\pi Z_K}{4} \left(\frac{q}{Z_{a_{1}}} + \frac{p_{K^0}}{Z_{K_{1}}}\right)^{\nu} \left(\frac{p_{\pi}}{Z_{a_{1}}} - \frac{p_{K^-}}{Z_{K_{1}}}\right)_{\nu} BW_{K^{*-}}^u \nonumber\\
    && - \frac{Z_\pi Z_K}{4} \left(\frac{q}{Z_{a_{1}}} + \frac{p_{K^-}}{Z_{K_{1}}}\right)^{\nu} \left(\frac{p_{\pi}}{Z_{a_{1}}} - \frac{p_{K^0}}{Z_{K_{1}}}\right)_{\nu} BW_{K^{*0}}^t  \nonumber\\
    && \left. + \frac{2}{3}Z_\pi Z_K m_s^2 \left(BW_{K^{*0}_0}^t - BW_{K^{*-}_0}^u\right)\right\},
\end{eqnarray}
where $q=p_{K^-} + p_{K^0} + p_{\pi^0}$, $u = {(p_{K^-} + p_{\pi^0})}^2$, $t = {(p_{K^0} + p_{\pi^0})}^2$, $s = {(p_{K^0} + p_{K^-})}^2$.

In the vector channel, a combination of convergent integrals arises
\begin{eqnarray}
    I_c = m_{s} I_{21} - (m_{s} - m_{u}) \left( I_{21} + m^2_u I_{31}\right).
\end{eqnarray}

Individual channel contributions to the process $\tau \to K^-K^+\pi^-\nu_{\tau}$ read ~\cite{Volkov:2024jnv}
\begin{eqnarray}
\label{amplitudeKKpi}
    \mathcal{M}_{A}^{\mu} & = & \frac{i}{2} Z_{\pi} BW_{a_1}^q \left[g^{\mu\nu}h_{A} - q^{\mu}q^{\nu}\right] \nonumber\\
    && \times\left\{\left(p_{K^+} - p_{K^-}\right)_{\nu}BW_{\rho^0}^s + \frac{Z_K}{2} \left(3 - \frac{m_s}{m_u}\right)\left(\frac{p_{K^+}}{Z_{K_{1}}} - \frac{p_{\pi}}{Z_{a_{1}}}\right)_{\nu}BW_{K^{*0}}^t\right. \nonumber\\
    && \left. + \frac{2}{3} Z_K \frac{m_s}{m_u}
    \left(p_{K^+} + p_{\pi^-} - p_{K^-}\right)_{\nu}BW_{K_{0}^{*0}}^t + \frac{2}{3} Z_K \left(2 - \frac{m_s}{m_u}\right)\left(p_{K^+} + p_{K^-} - p_{\pi^-}\right)_{\nu}BW_{f_{0}}^s\right\}, \nonumber\\
    \mathcal{M}_{V}^{\mu} & = &  2 h_{V} BW_{\rho}^q\left\{2 g_{\pi}^2 I_{30} BW_{\omega}^s + g_{K}^2 Z_{\pi} \left(\frac{1}{Z_{a_{1}}} + \frac{1}{Z_{K_{1}}}\right) I_{c} BW_{K^{*0}}^t \right\} e^{\mu \nu \lambda \delta} p_{\pi^- \nu} p_{K^{+}\lambda} p_{K^{-}\delta}, \nonumber\\
    \mathcal{M}_{P}^{\mu} & = & i BW_{\pi}^q q^{\mu} \left\{p_{\pi^+}^\nu \left(p_{K^+} - p_{K^-}\right)_{\nu}BW_{\rho^0}^s + \frac{Z_\pi Z_K}{2} \left(\frac{q}{Z_{a_{1}}} + \frac{p_{K^-}}{Z_{K_{1}}}\right)^{\nu} \left(\frac{p_{K^+}}{Z_{K_{1}}} - \frac{p_{\pi^-}}{Z_{a_{1}}}\right)_{\nu} BW_{K^{*0}}^t \right. \nonumber\\
    && \left. + \frac{4}{3}Z_\pi Z_K m_u^2 \left(2 - \frac{m_s}{m_u}\right) BW_{f_{0}}^s + \frac{4}{3}Z_\pi Z_K m_s^2 BW_{K^{*0}_0}^t \right\},
\end{eqnarray}

The amplitude for the decay $\tau \to \pi^- K^0 \bar{K^0} \nu_\tau$ is obtained from the amplitude (\ref{amplitudeKKpi}) by replacing the masses of the neutral kaons in the final state. In the second intermediate resonance, the neutral $K^{*0}$ and $K^{*0}_0$ mesons are replaced by the charged $K^{*-}$ and $K^{*-}_0$ mesons.

The results obtained for the processes under consideration are presented in Table~\ref{tab:KKpi}.
\begin{table}[h!]
\begin{center}
\begin{tabular}{cccc}
\hline
   & Br$(\tau \to K^- K^0 \pi^0 \nu_{\tau})$ & Br$(\tau \to K^0 \bar{K^0}\pi^-\nu_{\tau})$ & Br$(\tau \to K^- K^+ \pi^-\nu_{\tau})$ \\
\hline
NJL model~\cite{Volkov:2024jnv} & $1.48$ & $0.95$ & $1.04$ \\
\hline
PDG \cite{ParticleDataGroup:2026mpi} & $1.50 \pm 0.07$ & $1.55 \pm 0.24$ & $1.43 \pm 0.02$\\
BaBar & -- & -- & $1.34 \pm 0.03$ \cite{BaBar:2007chl} \\
Belle & $1.49 \pm 0.07$ \cite{Belle:2014mfl} & -- & $1.55 \pm 0.01$ \cite{Belle:2010fal} \\
\hline
\end{tabular}
\end{center}
\caption{The comparison of the branching fractions for the decays $\tau \to K K \pi \nu_{\tau}$ (in $Br \times 10^{-3}$).}
\label{tab:KKpi}
\end{table}

A similar description of the decay $\tau \to K K \pi \nu_{\tau}$ was provided in \cite{Dumm:2009kj} within the framework of chiral perturbation theory with resonances. This work highlights the dominant role of the vector channel. At the same time, the axial-vector channel dominates in all the processes we have described.

\section{$\tau \to K K K$}
Experimental estimates of the process width $\tau \to K^- K^+ K^-$ obtained by various collaborations differ from each other. The result of the BaBar collaboration $Br(\tau \to K^- K^+ K^-) = (1.58 \pm 0.25)\times 10^{-5}$~\cite{BaBar:2007chl}. The Belle collaboration obtained $Br(\tau \to K^- K^+ K^-) = (3.29 \pm 0.37)\times 10^{-5}$~\cite{Belle:2010fal}. This discrepancy in experimental results sparks interest in a theoretical investigation of this process. Such investigation was carried out, for example, in the work~\cite{Decker:1992kj} within the framework of the vector dominance model. However, the result obtained there turned out to be lower than the actual experimental data. 

\begin{figure}[h]
    \center{\includegraphics[scale = 0.5]{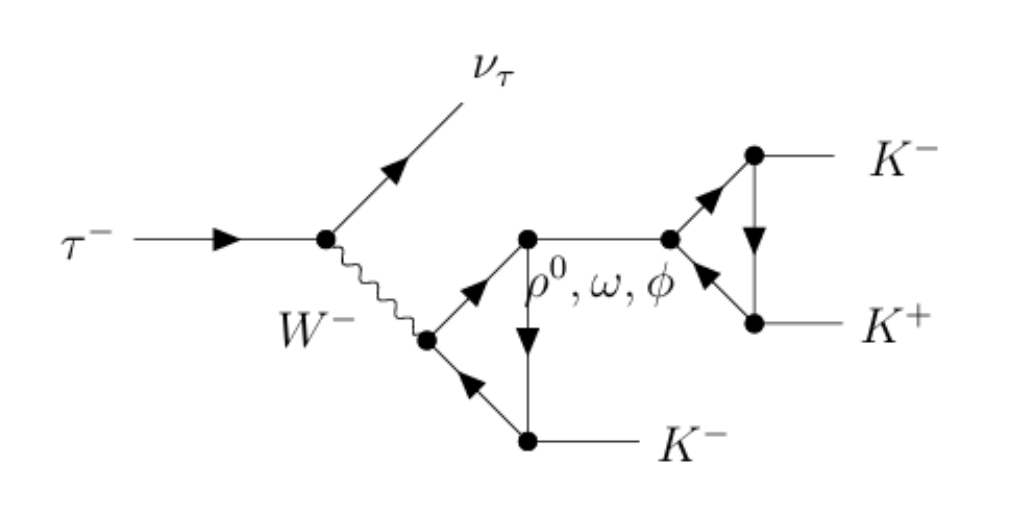}}
    \caption{Diagram describing contact term of decay $\tau \to K^- K^+ K^- \nu_\tau$.} 
    \label{diagram:3K:1}
\end{figure}

\begin{figure}[h]
    \center{\includegraphics[scale = 0.5]{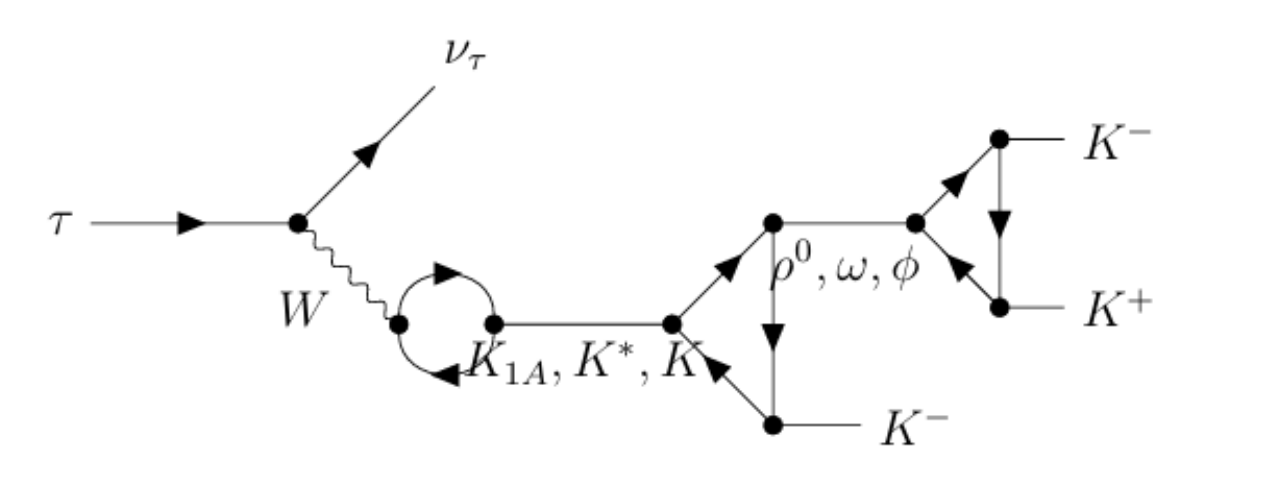}}
    \caption{Decay diagram for $\tau \to K^- K^+ K^- \nu_\tau$ with intermediate mesons.} 
    \label{diagram:3K:2}
\end{figure}

In the NJL model, this process was investigated in the work~\cite{Volkov:2023evp}. The axial-vector, vector, and pseudoscalar channels were taken into account. Diagrams of this process are shown in Figs.~\ref{diagram:3K:1} and \ref{diagram:3K:2}.

The amplitude of this process takes the following form:
\begin{equation}
    \mathcal{M} = G_{F} V_{us} L_{\mu} \left\{\mathcal{M}_{A} + \mathcal{M}_{V} + \mathcal{M}_{P}\right\}^{\mu},
\end{equation}
where individual contributions are~\cite{Volkov:2023evp}
\begin{eqnarray}
    \mathcal{M}_{A}^{\mu} & = & \frac{i}{8} (m_{s} + m_{u}) \frac{Z_{K}}{g_{K}} \left[BW_{K_1(1270)}^q \sin^2{\alpha} + BW_{K_1(1400)}^q \cos^2{\alpha}\right]\left[g^{\mu\nu}h_{A} - q^{\mu}q^{\nu}\right] \nonumber\\
    && \times\left\{g_{\rho}^2 BW_{\rho^0}^{p_{K^+} + p_{K^-}^{(1)}} + g_{\omega}^2 BW_{\omega}^{p_{K^+} + p_{K^-}^{(1)}} + 2g_{\phi}^2BW_{\phi}^{p_{K^+} + p_{K^-}^{(1)}}\right\}\left(p_{K^+} - p_{K^-}^{(1)}\right)_{\nu} + \left(p_{K^-}^{(1)} \leftrightarrow p_{K^-}^{(2)}\right), \nonumber\\
    \mathcal{M}_{V}^{\mu} & = & 2 g_{K} I_{c} h_{V} BW_{K^{*-}}^q \left\{g_{\rho}^{2} BW_{\rho^0}^{p_{K^+} + p_{K^-}^{(1)}} + g_{\omega}^{2} BW_{\omega}^{p_{K^+} + p_{K^-}^{(1)}} - 2 g_{\phi}^{2} BW_{\phi}^{p_{K^+} + p_{K^-}^{(1)}} \right\} \nonumber\\
    && \times e^{\mu \nu \lambda \delta} p_{K^+\nu} p_{K^{-}\lambda}^{(1)} p_{K^{-}\delta}^{(2)} + \left(p_{K^-}^{(1)} \leftrightarrow p_{K^-}^{(2)}\right), \nonumber\\
    \mathcal{M}_{P}^{\mu} & = & \frac{i}{4} (m_{u} + m_{s}) \frac{Z_{K}}{g_{K}} BW_{K^-}^q q^{\mu} \left\{g_{\rho}^2 BW_{\rho^0}^{p_{K^+} + p_{K^-}^{(1)}} + g_{\omega}^2 BW_{\omega}^{p_{K^+} + p_{K^-}^{(1)}} \right.\nonumber\\
    && \left.+ 2g_{\phi}^2 BW_{\phi}^{p_{K^+} + p_{K^-}^{(1)}} \right\}p_{K^-}^{(2)\nu}\left(p_{K^+} - p_{K^-}^{(1)}\right)_{\nu} + \left(p_{K^-}^{(1)} \leftrightarrow p_{K^-}^{(2)}\right),
\end{eqnarray}
where
\begin{eqnarray}
    I_c =I_{21} + m_{u}(m_{s} - m_{u})I_{31},
\end{eqnarray}

The branching fraction of this process, calculated using this amplitude, takes the following value~\cite{Volkov:2023evp}
\begin{eqnarray}
    Br(\tau \to K^- K^+ K^- \nu_\tau) = (2.0 \pm 0.3) \times 10^{-5}.
\end{eqnarray}

The averaged experimental value provided in the PDG~\cite{ParticleDataGroup:2026mpi}
\begin{eqnarray}
    Br(\tau \to K^- K^+ K^- \nu_\tau)_{exp} = (2.2 \pm 0.8) \times 10^{-5}.
\end{eqnarray}

The amplitude for the process $\tau \to K^- K^0 \bar{K}^0 \nu_\tau$ has a structure similar to that of the amplitude for $\tau \to K^- K^+ K^- \nu_\tau$, with a few differences. Firstly, the process $\tau \to K^- K^0 \bar{K}^0 \nu_\tau$ does not contain identical particles. Secondly, it involves a charged $\rho$ meson as an intermediate state, and, thirdly, it features different relative signs between the various contributions
\begin{eqnarray}
    \mathcal{M}_{A}^{\mu} & = & \frac{i}{8} (m_{s} + m_{u}) \frac{Z_{K}}{g_{K}} \left[BW_{K_1(1270)}^q \sin^2{\alpha} + BW_{K_1(1400)}^q \cos^2{\alpha}\right]\left[g^{\mu\nu}h_{A} - q^{\mu}q^{\nu}\right] \nonumber\\
    && \times\left\{\left[g_{\rho}^2 BW_{\rho^0}^{p_{\bar{K}^0} + p_{K^0}} - g_{\omega}^2 BW_{\omega}^{p_{\bar{K}^0} + p_{K^0}} - 2g_{\phi}^2BW_{\phi}^{p_{\bar{K}^0} + p_{K^0}}\right]\left(p_{\bar{K}^0} - p_{K^0}\right)_{\nu}\right.\nonumber\\
    && \left.- 2g_{\rho}^2 BW_{\rho^-}^{p_{K^-} + p_{K^0}}\left(p_{K^-} - p_{K^0}\right)_{\nu}\right\}, \nonumber\\
    \mathcal{M}_{V}^{\mu} & = & 2 m_{u} g_{K} I_{c} h_{V} BW_{K^{*-}} \left\{g_{\rho}^{2} BW_{\rho^0}^{p_{\bar{K}^0} + p_{K^0}} - g_{\omega}^{2} BW_{\omega}^{p_{\bar{K}^0} + p_{K^0}} + 2 g_{\phi}^{2} BW_{\phi}^{p_{\bar{K}^0} + p_{K^0}} - 2g_{\rho}^2 BW_{\rho^-}^{p_{K^-} + p_{K^0}}\right\} \nonumber\\
    && \times e^{\mu \nu \lambda \delta} p_{K^-\nu} p_{\bar{K}^{0}\lambda} p_{K^{0}\delta}, \nonumber\\
    \mathcal{M}_{P}^{\mu} & = & \frac{i}{4} (m_{u} + m_{s}) \frac{Z_{K}}{g_{K}} BW_{K^-} q^{\mu} \left\{\left[g_{\rho}^2 BW_{\rho^0}^{p_{\bar{K}^0} + p_{K^0}} - g_{\omega}^2 BW_{\omega}^{p_{\bar{K}^0} + p_{K^0}} \right.\right.\nonumber\\
    && \left.\left.- 2g_{\phi}^2 BW_{\phi}^{p_{\bar{K}^0} + p_{K^0}}\right] p_{K^-}^{\nu}\left(p_{\bar{K}^0} - p_{K^0}\right)_{\nu} - 2g_{\rho}^2 BW_{\rho^-}^{p_{K^-} + p_{K^0}}p_{\bar{K}^0}^{\nu}\left(p_{K^-} - p_{K^0}\right)_{\nu}\right\},
\end{eqnarray}

The branching fraction of this decay, obtained in the NJL model~\cite{Volkov:2023evp}
\begin{eqnarray}
    Br(\tau \to K^- K^0 \bar{K}^0 \nu_\tau) = (1.9 \pm 0.3) \times 10^{-5}.
\end{eqnarray}

Within the model uncertainty, the result obtained is consistent with the result for the process $\tau \to K^- K^+ K^- \nu_\tau$ which confirmed by isospin symmetry.

\section{Conclusion}
In this review, it has been demonstrated that the local NJL quark model which relies on only six internal parameters can be used to describe almost all known $\tau$ decays with production of three pseudoscalar mesons in the final state. It should be noted that only four free model parameters were used to describe the aforementioned decays: the quark masses, the cutoff parameter, and the 't Hooft parameter. This work serves as a natural continuation of the review~\cite{Volkov:2017arr}, which primarily examined $\tau$ lepton decays resulting in two mesons in the final state, as well as the four-particle decay $\tau \to \pi \pi \eta (\eta') \nu_\tau$. For this reason, these decays were not considered in the present work. Furthermore, a simpler version of the NJL model was used in this work, in which only the ground states of the mesons were considered.

This review has shown that the axial-vector channel provides the dominant contribution in all the decays.

The considered decays are of particular interest because it is possible to describe them using the simplest version of a local-type NJL model, which contains a minimal number of internal parameters. A description of further, more complex decays will inevitably require taking into account intermediate radially excited states. This will require going beyond the simplest local NJL model. In particular, an extended NJL model could be helpful here.

The results for all the decays considered are presented in Table~\ref{tab}. Calculations have shown that the processes described proceed via three main intermediate channels: axial-vector, vector, and pseudoscalar. The axial-vector channel is the dominant channel in most processes. In this channel, the inclusion of secondary intermediate resonances—associated with vector and scalar particles—plays an important role. Accounting for the pseudoscalar channel yields smaller contributions. However, an important role is played here by the fact that this channel exhibits destructive interference with the axial-vector channel. Taking all these channels into account will likely also play an important role in describing other decay processes of the $\tau$-lepton.

\begin{table}[h!]
\begin{center}
\begin{tabular}{cccc}
\hline
Decay mode & NJL mode & Data~\cite{ParticleDataGroup:2026mpi}, & The factor \\
\hline
$\tau \to \pi^- \pi^0 \pi^0 \nu_\tau$ 	  & 9.15 $\pm$ 1.37~\cite{Volkov:2024wsu} &  9.26 $\pm$ 0.10 &  $\times 10^{-2}$\\
$\tau \to \bar{K}^0 \pi^- \pi^0 \nu_\tau$ & 3.70 $\pm$ 0.55~\cite{K:2023kgj}      &  3.82 $\pm$ 0.13 &  $\times 10^{-3}$\\
$\tau \to K^- \pi^+ \pi^- \nu_\tau$       & 3.27 $\pm$ 0.49~\cite{K:2023kgj}      &  3.45 $\pm$ 0.07 &  $\times 10^{-3}$\\
$\tau \to K^- \pi^0 \pi^0 \nu_\tau$       & 0.68 $\pm$ 0.10~\cite{K:2023kgj}      &  0.65 $\pm$ 0.22 &  $\times 10^{-3}$\\
$\tau \to K^- \pi^0 \eta \nu_\tau$        & 3.9 $\pm$ 0.7~\cite{Volkov:2023pmy}   &  4.8 $\pm$ 1.2   &  $\times 10^{-5}$\\
$\tau \to \bar{K}^0 \pi^- \eta \nu_\tau$  & 7.8 $\pm$ 1.3~\cite{Volkov:2023pmy}   &  9.4 $\pm$ 1.5   &  $\times 10^{-5}$\\
$\tau \to K K^- \eta \nu_\tau$            & 1.6 $\pm$ 0.2~\cite{Volkov:2023pmy}   &  $<$ 9.0         &  $\times 10^{-6}$\\
$\tau \to K \eta \eta \nu_\tau$           & 1.0 $\pm$ 0.15~\cite{Volkov:2023pmy}       &  $<$ 300         &  $\times 10^{-8}$\\
$\tau \to K^- K^0 \pi^0 \nu_\tau$         & 1.48 $\pm$ 0.22~\cite{Volkov:2024jnv}      &  1.50 $\pm$ 0.07 &  $\times 10^{-3}$\\
$\tau \to K^0 \bar{K}^0 \pi^- \nu_\tau$   & 0.95 $\pm$ 0.14~\cite{Volkov:2024jnv}      &  1.55 $\pm$ 0.24 &  $\times 10^{-3}$\\
$\tau \to K^- K^+ \pi^- \nu_\tau$         & 1.04 $\pm$ 0.16~\cite{Volkov:2024jnv}      &  1.43 $\pm$ 0.02 &  $\times 10^{-3}$\\
$\tau \to K^- K^+ K^- \nu_\tau$           & 2.0 $\pm$ 0.3~\cite{Volkov:2023evp}   &  2.2 $\pm$ 0.8 &  $\times 10^{-5}$\\
$\tau \to K^- K^0 \bar{K}^0 \nu_\tau$     & 1.9 $\pm$ 0.3~\cite{Volkov:2023evp}   &  - &  $\times 10^{-5}$\\
$\tau \to \pi \pi \eta \nu_\tau$ 	      & 1.46 $\pm$ 0.22~\cite{Volkov:2013zba}      &  1.39 $\pm$ 0.10 &  $\times 10^{-3}$\\
$\tau \to \pi \pi \eta' \nu_\tau$ 	      & 0.09 $\pm$ 0.014~\cite{Volkov:2013zba}      &  $<$ 1.2  &  $\times 10^{-5}$\\
$\tau \to \pi \eta \eta \nu_\tau$ 	      & 6.0 $\pm$ 0.9~\cite{Volkov:2025acj}   &  $<$ 7.4 &  $\times 10^{-6}$\\
$\tau \to \pi \eta \eta' \nu_\tau$ 	      & 4.0 $\pm$ 0.6~\cite{Volkov:2025acj}   &  - &  $\times 10^{-7}$\\
\hline
\end{tabular}
\end{center}
\caption{Branching fractions of considered decays}
\label{tab}
\end{table} 

\subsection*{Acknowledgments}
The authors thank prof. A. B. Arbuzov for useful discussions.

\newpage

\newpage

\end{document}